\documentclass[pra,twocolumn,superscriptaddress,showpacs,floatfix]{revtex4-1}

\usepackage{amsmath,amssymb,amsfonts}
\usepackage{mathcomp}
\usepackage{mathrsfs}
\usepackage{comment}
\usepackage{graphicx}
\usepackage{txfonts}
\usepackage{epstopdf}
\usepackage[T1]{fontenc}
\usepackage[title]{appendix}
\usepackage{color}

\usepackage{xcolor}
\usepackage{physics}
\usepackage{bbold}
\usepackage{footnote}

\usepackage{pgf}
\usepackage{pgfplots}
\pgfplotsset{compat=1.15}
\usepackage{float}
\usepackage[caption=false]{subfig}
\usepackage[utf8]{inputenc}

\usepackage{xr-hyper} 
\usepackage[unicode]{hyperref} 
\hypersetup{
	unicode=true,                                           
	plainpages=false,
	pdffitwindow=true,                                      
	colorlinks=true,                                        
	linkcolor=blue,                                        
	citecolor=blue,                                         
	filecolor=blue,                                        
	urlcolor=blue                                          
}

\usepackage{tikz}
\usetikzlibrary{arrows.meta, decorations.pathmorphing}

\newcommand{\refeq}[1]{Eq.~(\ref{#1})}

\newcommand{\reffig}[1]{Fig.~\ref{#1}}

\newcommand*\colvec[3][]{
	
	\begin{pmatrix}\ifx\relax#1\relax\else#1\\\fi#2\\#3\end{pmatrix}
}

\newcommand{\const}{\mathrm{const}}

\newcommand{\qmean}[1]{\langle{#1}\rangle}

\usepackage{bm} 

\usepackage{xparse} 

\ExplSyntaxOn
\seq_new:N \g__sortbib_order_seq
\prop_new:N \g__sortbib_seen_prop
\prop_new:N \l__sortbib_items_prop
\seq_new:N \l__sortbib_all_keys_seq
\seq_new:N \l__sortbib_raw_seq
\bool_new:N \g__sortbib_collect_bool
\tl_new:N \l__sortbib_entry_tl

\bool_gset_true:N \g__sortbib_collect_bool

\cs_new_protected:Npn \__sortbib_record_cite:n #1
  {
    \bool_if:NT \g__sortbib_collect_bool
      {
        \clist_map_inline:nn {#1}
          {
            \str_if_eq:nnF {##1} {*}
              {
                \prop_if_in:NnF \g__sortbib_seen_prop {##1}
                  {
                    \prop_gput:Nnn \g__sortbib_seen_prop {##1} {}
                    \seq_gput_right:Nn \g__sortbib_order_seq {##1}
                  }
              }
          }
      }
  }

\cs_set_eq:NN _sortbib_record_cite:n

\cs_new_protected:Npn \__sortbib_save:nn #1 #2
  {
    \prop_put:Nnn \l__sortbib_items_prop {#1} {#2}
    \seq_put_right:Nn \l__sortbib_all_keys_seq {#1}
  }

\cs_new_protected:Npn \__sortbib_getkey_opt:nw #1 [#2] #3 #4 \q_stop
  { \__sortbib_save:nn {#3} {#1} }

\cs_new_protected:Npn \__sortbib_getkey_noopt:nw #1 #2 #3 \q_stop
  { \__sortbib_save:nn {#2} {#1} }

\cs_new_protected:Npn \__sortbib_store:n #1
  {
    \tl_if_head_eq_charcode:nNTF {#1} [
      { \__sortbib_getkey_opt:nw {#1} #1 \q_stop }
      { \__sortbib_getkey_noopt:nw {#1} #1 \q_stop }
  }

\cs_new_protected:Npn \__sortbib_output:n #1
  {
    \seq_set_split:Nnn \l__sortbib_raw_seq { \bibitem } {#1}
    \seq_pop_left:NN \l__sortbib_raw_seq \l__sortbib_entry_tl
    \tl_use:N \l__sortbib_entry_tl
    \prop_clear:N \l__sortbib_items_prop
    \seq_clear:N \l__sortbib_all_keys_seq
    \seq_map_inline:Nn \l__sortbib_raw_seq
      { \tl_if_blank:nF {##1} { \__sortbib_store:n {##1} } }
    \seq_map_inline:Nn \g__sortbib_order_seq
      {
        \prop_pop:NnNTF \l__sortbib_items_prop {##1} \l__sortbib_entry_tl
          {
            \tl_put_left:Nn \l__sortbib_entry_tl { \bibitem }
            \tl_use:N \l__sortbib_entry_tl
          }
          { }
      }
    \seq_map_inline:Nn \l__sortbib_all_keys_seq
      {
        \prop_pop:NnNTF \l__sortbib_items_prop {##1} \l__sortbib_entry_tl
          {
            \tl_put_left:Nn \l__sortbib_entry_tl { \bibitem }
            \tl_use:N \l__sortbib_entry_tl
          }
          { }
      }
  }

\cs_new_protected:Npn \__sortbib_patch_env:
  {
    \bool_gset_false:N \g__sortbib_collect_bool
    \cs_set_eq:NN \__sortbib_orig_begin:n \thebibliography
    \cs_set_eq:NN \__sortbib_orig_end: \endthebibliography
    \RenewDocumentEnvironment{thebibliography}{ m +b }
      {
        \__sortbib_orig_begin:n {##1}
        \__sortbib_output:n {##2}
      }
      {
        \__sortbib_orig_end:
      }
  }

\AtBeginDocument{ \__sortbib_patch_env: }
\ExplSyntaxOff

\begin{document}

\title{Mpemba Effect in Quantum Chaotic Systems: Mechanisms from Typical Thermalization to State-Resolved Relaxation}

\author{Yavor M. Yordanov}
\affiliation{Center for Quantum Technologies, Department of Physics, St. Kliment Ohridski University of Sofia, James Bourchier 5 blvd, 1164 Sofia, Bulgaria}
\author{Venelin P. Pavlov}
\affiliation{Center for Quantum Technologies, Department of Physics, St. Kliment Ohridski University of Sofia, James Bourchier 5 blvd, 1164 Sofia, Bulgaria}
\author{Peter A. Ivanov}
\affiliation{Center for Quantum Technologies, Department of Physics, St. Kliment Ohridski University of Sofia, James Bourchier 5 blvd, 1164 Sofia, Bulgaria}
\author{Charlie Nation}
\affiliation{National Physical Laboratory, Teddington, United Kingdom}

\begin{abstract}
The presence or absence of thermalization from a non-equilibrium initial state in a closed quantum system is well captured by adherence to the eigenstate thermalization hypothesis (ETH), which can be understood via an effective description of a system in terms of random matrix theory (RMT). Of more recent interest has been describing the key mechanisms that control the timescales of thermalization. The quantum Mpemba effect (QME) occurs precisely when these timescales vary in a counter-intuitive manner, whereby initially further from equilibrium 'hotter' states equilibrate faster than 'cooler' states. We show that for two RMT descriptions valid in different regimes, differing mechanisms for the Mpemba effect can be identified. Typical thermalization, which completely randomizes the eigenvectors and keeps only the energy distribution of the preparation, predicts that local observables relax according to the same law as the survival probability of the initial state; it then also relates the trace-distance QME to its intrinsic, information-geometric counterpart. Beyond the typicality regime, for broader preparations, or those with strongly structured energy distributions, we develop a state-resolved RMT description of the Mpemba effect through the energy-dependent local density of states and its overlap with the initial state. Our results are numerically tested on spin systems achievable in trapped-ion experiments, namely the multimode quantum Rabi model and a long-range Ising model.
\end{abstract}

\maketitle

\section{Introduction}
Understanding how isolated quantum many-body systems approach thermal equilibrium under unitary evolution remains a central question in nonequilibrium quantum statistical mechanics. While the eigenstate thermalization hypothesis (ETH) provides a framework for explaining the emergence of thermal equilibrium, it does not, by itself, generally determine the timescales over which equilibrium is approached. These timescales depend on additional dynamical information, including the spectral structure of the initial state and correlations between energy eigenstates and observable matrix elements \cite{Capizzi2025,Wang2022,Brenes2021}. Understanding the mechanisms that govern relaxation rates therefore represents an important problem beyond the conventional ETH framework.

Typically, the process of thermalization in a system is related to the loss of local information about its initial state \cite{Deutsch1991,Srednicki1994,Rigol2008,Polkovnikov2011}. Still, the rate at which the equilibrium state is approached may depend on the detailed information of the initial state. A celebrated example of this is the classical Mpemba effect where a hot sample can cool faster than a colder one \cite{Mpemba1969,Lasanta2017,Lu2017,Klich2019}. Recently, it was shown that the Mpemba effect has a quantum analog, the quantum Mpemba effect (QME), defined as an anomalous dynamical relaxation in which a system initially further from equilibrium relaxes faster than a system closer to equilibrium \cite{Ares2025,Teza2026}. In open quantum systems which mimic the classical counterpart, the Mpemba effect is related to the suppression of the slowest decay mode of the Liouvillian \cite{Carollo2021,Chatterjee2023,Nava2024,Wang2026,Liu2026,Zhang2025,Aharony2024}.

The QME has been proposed in isolated quantum systems undergoing unitary evolution \cite{Ares2023}. Here a system which possesses conserved charges, beginning from a configuration that breaks a symmetry, restores it faster when the initial state shows a greater degree of symmetry breaking. In integrable quantum systems with ${\rm U}(1)$ symmetry the QME can be exactly explained in terms of charge distribution properties in the initial state \cite{Rylands2024}. A semiclassical approach based on the time-dependent spin-wave approximation has been applied in generic ${\rm U}(1)$-symmetric long-range interacting spin systems where the QME occurs due to the quantum fluctuations of the magnetization which drive the restoration of symmetry \cite{Yamashika2026}. Experimental observations of the QME in quantum simulations have been performed with trapped ions \cite{Zhang2025,Aharony2024,Joshi2024} and a superconducting quantum processor \cite{Xu2026}. 

Despite the theoretical and experimental success in explaining the QME in isolated integrable and non-integrable ${\rm U}(1)$-symmetric quantum systems \cite{Muller2026,Sugimoto2025,Yu2026,Hallam2026,Zheng2026} and the connection to resource theories \cite{Turkeshi2025,Summer2026,Aditya2026,Li2026}, much less is known about the origin of the QME in non-integrable systems which possess no conserved charges except the energy. Recent works draw attention to the existence of the QME in such systems where it cannot be explained by the restoration of a broken symmetry but rather is related to the properties of the energy density of the initial state \cite{Summer2026,Bhore2025}.  

In this work we investigate the QME in quantum ergodic systems without global symmetries, where anomalous relaxation cannot be attributed to symmetry restoration. Our central aim is to identify microscopic mechanisms that determine the initial-state dependence of relaxation timescales, a question not generally resolved by the conventional ETH framework. We focus on the thermalization of local observables and develop two complementary random matrix theory (RMT) descriptions of their relaxation dynamics. We derive an analytical result for the time evolution of the trace-distance in terms of Bloch vector components. Based on this we discuss two distinct approaches explaining the occurrence of the QME. The first approach relies on the \emph{typical thermalization} of a local observable. 
Here the relaxation rate toward the stationary state is controlled by the decay function which 
depends on the energy probability distribution of the initial state. Using this, the QME can be understood in terms of different initial energy level population distributions. 
The relaxation decay of an initial state further from equilibrium becomes faster when the width of the population distribution is broader, so that more energy states are involved in the relaxation to equilibrium. Based on this we determine a simple condition for the crossing of two trace-distances at the Mpemba time. In the second approach, which we call \emph{state-resolved relaxation}, each unperturbed state spreads over the eigenstates with a local density of states whose energy width depends on its energy. The rate at which the equilibrium state is reached is determined by the energy width, such that a larger width leads to faster decay. Hence, the QME can be understood in terms of an initial eigenstate population which, for the hotter state, is higher in regions of larger energy width.

Using the apparatus of typical thermalization we also study the recently proposed variation of QME, known as the intrinsic quantum Mpemba effect (IQME) \cite{Qian2025}. In IQME the deviation from the equilibrium state is measured along the trajectory of the system on the information-geometric manifold of possible density matrices. Similarly to the classical brachistochrone problem, here one finds that the system does not necessarily evolve along a geodesic curve, which renders the analytical evaluation of the proposed distance measure difficult for a generic system. We show that one can describe IQME analytically for the trajectories predicted by typical thermalization. Using the model of typical thermalization we confirm the observation of Ref. \cite{Qian2025} that for a generic initial state QME and IQME do not correlate, and we describe the situation in which they do.

We numerically test the analytical predictions using two quantum systems achievable in trapped-ion experiments, namely, a multimode quantum Rabi model and a long-range transverse Ising chain with broken ${\rm U}(1)$ symmetry. We also discuss the conditions under which each of the proposed approaches is suitable for describing the relaxation dynamics of a spin observable and the emergence of the QME.

The paper is organized as follows: Definitions suitable for describing the QME and the IQME are presented in Sec. \ref{set}. In Sec. \ref{RMT_O}  we discuss two frameworks based on RMT models capable of describing the emergence of QME. In Sec. \ref{n} we show that our theoretical predictions are compatible with numerical computations using two quantum spin systems. Finally, the conclusions are presented in Sec. \ref{D}.

\section{Set-up}\label{set}

\subsection{Trace-distance Quantum Mpemba Effect}
Consider an isolated system described by a Hamiltonian $\hat{H}$ with eigenvectors $|\psi_{\mu}\rangle$ and eigenenergies $E_{\mu}$ that acts on a Hilbert space divided into two subspaces, $\mathcal{H}=\mathcal{H}_A\otimes \mathcal{H}_B$. Here $\mathcal{H}_A$ is a local Hilbert space corresponding to a subsystem (spin) with $\dim \mathcal H_{A}=2$ and $\mathcal{H}_B$ is a larger Hilbert space, which plays the role of a finite many-body quantum bath. The total dimension of the Hilbert space is $\dim \mathcal H=\mathcal{N}\gg1$. The system is initially prepared in a state with density matrix $\hat{\rho}_{0}$, which evolves unitarily according to $\hat{\rho}(t)=\hat{U}(t)\hat{\rho}_{0}\hat{U}(t)^{\dag}$ with $\hat{U}(t)=e^{-i\hat{H}t}$ (we set $\hbar=1$). Further, the subsystem $A$ is described by the reduced density matrix $\hat{\rho}_{A}(t)={\rm Tr}_{B}\hat{\rho}(t)$ which in the long-time limit approaches equilibrium described by the diagonal ensemble $\hat{\rho}_{{\rm DE},A}=\Tr_B\hat\rho_{\rm{DE}},\,\hat\rho_{\rm{DE}}=\sum_{\mu}\rho_{0\mu\mu}|\psi_{\mu}\rangle\langle\psi_{\mu}|$, where $\rho_{0\mu\mu}=\langle\psi_{\mu}|\hat{\rho}_{0}|\psi_{\mu}\rangle$ is the energy level population. To quantify the separation of a subsystem $A$ from equilibrium we use the trace-distance measure,
\begin{equation}
\mathcal{D}(\hat{\rho}_{A}(t)||\hat{\rho}_{{\rm DE},A})=\frac{1}{2}{\rm Tr}\sqrt{(\hat{\rho}_{A}(t)-\hat{\rho}_{{\rm DE},A})^{2}}.\label{distance}
\end{equation}
The Mpemba effect requires that a system initially further from equilibrium relaxes faster than a system closer to equilibrium. The strict definition is that the Mpemba effect (for a "hot" state with trace-distance $\mathcal{D}_{\rm h}(t)$ and a "cold" state with $\mathcal{D}_{\rm c}(t)$, such that $\mathcal{D}_{\rm c}(0)<\mathcal{D}_{\rm h}(0)$) occurs if there exists a "Mpemba time" $\tau>0$, such that $\mathcal{D}_{\rm h}(\tau)=\mathcal{D}_{\rm c}(\tau)$ and $\mathcal{D}_{\rm h}(t)<\mathcal{D}_{\rm c}(t)$ for most times (i.e. excluding fluctuations) $t>\tau$. The last condition ensures that we do not count early-time oscillatory behavior as Mpemba crossings. In our numerics we observe monotonic decay of $\mathcal{D}(t)$ for $t$ smaller than the typical relaxation timescales and the inequality is trivially satisfied. We have also tacitly assumed that $\tau$ is small enough with respect to the typical equilibration timescale so that thermal fluctuations can be neglected. 

It is convenient to parametrize $\hat{\rho}_{A}(t)$ with its Bloch vector components $r_i(t)={\rm Tr}_{A}(\hat{\rho}_{A}(t)\sigma_{i})={\rm Tr}(\hat{\rho}(t)\sigma_{i})$, namely $\hat{\rho}_A(t)=\frac{1}{2}(1+\vb r(t)\cdot \bm \sigma)$, where $\sigma_{i}$ ($i=x,y,z$) are the Pauli matrices and $\bm \sigma=(\sigma_{x},\sigma_{y},\sigma_{z})$. In a similar fashion we can write $\hat{\rho}_{{\rm DE},A}=\frac{1}{2}(1+\vb r_{\infty}\cdot \bm \sigma)$, where $\vb r_{\infty}={\rm Tr}_{A}(\hat{\rho}_{{\rm DE},A}\bm\sigma)$. Hence, the trace-distance is given by $\mathcal{D}(\hat{\rho}_{A}(t)||\hat{\rho}_{{\rm DE},A})=(1/4){\rm Tr}\sqrt{((\vb r(t)-\vb r_{\infty})\cdot \bm \sigma)^{2}}$. Using that for any two vectors $\vb a$ and $\vb b$ we have $(\vb a\cdot \bm \sigma)( \vb b\cdot \bm \sigma )=\vb a\cdot \vb b+ i\bm \sigma\cdot ({\vb a}\times {\vb b})$, the trace-distance becomes 
\begin{equation}
\mathcal{D}(\hat{\rho}_{A}(t)||\hat{\rho}_{{\rm DE},A})=\frac{1}{2}|\vb r(t)-\vb r_{\infty}|.\label{TDB}
\end{equation}
Expression (\ref{TDB}) is suitable for further numerical and analytical study because it represents the trace-distance as a difference of two Bloch vectors, whose components are simply the expectation values of the spin observables. Thus we can describe the Mpemba effect using random matrix theory models of observable time evolution.

\subsection{Intrinsic Quantum Mpemba Effect}
\begin{figure}
    \centering
    \includegraphics{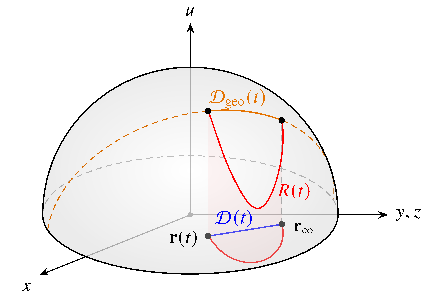}
    \caption{Illustration of the different ways to measure distance to equilibrium. The red curve in the equatorial hyperplane depicts the movement of the Bloch vector from time $t$ to infinity. The $z$-axis has been suppressed.}
    \label{fig:distance_measures}
\end{figure}

Until now we measured the separation of a system from its equilibrium state using the trace-distance metric. While convenient, it is not the most natural measure from the point of view of quantum information geometry. A metric that is Riemannian, monotone, Fisher-adjusted and Fubini-Study adjusted is the so-called Bures distance \cite{Sommers2003}
\begin{equation}
\mathcal{D}_{\rm B}(\hat{\rho}_{1},\hat{\rho}_{2})=\sqrt{2-2\sqrt{\mathcal{F}(\hat{\rho}_{1},\hat{\rho}_{2})}},\label{BD}
\end{equation}
where $\mathcal{F}(\hat{\rho}_{1},\hat{\rho}_{2})=\qty({\rm Tr}\sqrt{\sqrt{\hat{\rho}_{1}}\hat{\rho}_{2}\sqrt{\hat{\rho}_{1}}})^2$ is the Uhlmann fidelity. Throughout this section, all density matrices refer to the spin subsystem, but we have suppressed the index $A$ to simplify the notation. Using the Bures distance (\ref{BD}) one can construct the line element $\dd s^{2}=\mathcal{D}^2_{\rm B}(\hat{\rho},\hat{\rho}+\dd\hat{\rho})$. 
For a simple spin system we can also express it in terms of the Bloch vector as
\begin{equation}
\dd s^{2}=\frac{1}{4}\qty(\dd\vb r^{2}+\frac{(\vb r\cdot \dd\vb r)^{2}}{1-r^{2}}),
\end{equation}
where $r=|\vb r|$. Upon introducing the auxiliary coordinate $u=\sqrt{1-r^2}\in[0,1]$ one easily sees that the manifold of density matrices is the upper half of the 3-dimensional sphere $S^3$ ($x^2+y^2+z^2+u^2=1,u\geq0$), embedded in $\mathbb R^4$ with the Euclidean metric $\dd s^2=\frac{1}{4}(\dd \vb r^2+\dd u^2)$. As the system evolves, it traces out a path on the manifold with length $l(t)=\int_{0}^{t}(\dd  s/\dd t^{\prime})\dd t^{\prime}$. The remaining path length, given by
\begin{equation}
R(t)=l(\infty)-l(t),
\end{equation}
is a suitable measure for the separation between the system and its stationary state. The intrinsic quantum Mpemba effect \cite{Qian2025} is defined, analogously to the trace-distance QME, as the phenomenon in which the remaining path length for a "hot" state with a larger total path $R_{\rm h}(0)=l_{\rm h}(\infty)$ becomes equal to that of a "cold" state with $R_{\rm c}(0)<R_{\rm{h}}(0)$, i.e. $R_{\rm h}(\tau)=R_{\rm c}(\tau)$ for some $\tau>0$. The IQME can also be thought of as a quantum analog of the brachistochrone problem, in which the path of fastest descent is not a straight line. 
In this geometric picture, a natural distance measure for the "normal" QME is the geodesic distance of the Bures metric rather than the trace-distance (\ref{distance})
\begin{equation}
    \mathcal{D}_\mathrm{geo}(\hat \rho_1,\hat \rho_2)=\arccos\sqrt{\mathcal{F}(\hat\rho_1,\hat\rho_2)}.\label{geo}
\end{equation}
It is easy to see that QME in the geodesic distance is equivalent to QME in the Uhlmann fidelity. The different ways to measure separation from equilibrium in QME and IQME are illustrated in Fig. \ref{fig:distance_measures}. 

Qian et al. \cite{Qian2025} compared QME and IQME numerically for a Markovian open system and a random quantum circuit and found that they are, in general, uncorrelated. We will later address this question analytically from the point of view of typical thermalization.

\section{Random matrix models of observable time evolution}\label{RMT_O}

The common idea of the two models that we will introduce shortly is that for generic large-dimensional systems one can replace the true Hamiltonian with a properly chosen ensemble of random matrices. Then for a large class of observables $\hat O$ the time evolution $\qmean{\hat O(t)}$ turns out to be a self-averaging quantity, i.e. the vast majority of the Hamiltonians in the ensemble produce the same time dependence, which can be calculated as an ensemble average.

\subsection{Typical thermalization}

The simplest possible random matrix model is the so-called typical thermalization, in which one assumes that the eigenvectors of the Hamiltonian are "typical" representatives of $\mathrm{U}(\mathcal{N})$ and averages them over the group. It predicts Bloch vector time evolution given by \cite{Reimann2016,Reimann2019} 
\begin{equation}
\vb r(t)=|\chi(t)|^2\vb d+\vb r_\infty, \label{bv}
\end{equation}
where $\vb d=(\vb r(0)-\vb r_{\infty})$. Geometrically, this means that the Bloch vector traces out a straight line in the interior of the Bloch sphere. The decay function which controls the speed at which the quantum system approaches the stationary state is given by \cite{Reimann2019} (see Appendix \ref{TT}),
\begin{equation}
\chi(t)=\sum_{\mu}\rho_{0\mu\mu}e^{iE_{\mu}t}.\label{DK1}
\end{equation}
Its properties are such that $\chi(0)=1$ and the long-time average of the Bloch vector is $\vb r_\infty$. Eq. (\ref{DK1}) introduces an explicit dependence on the initial state, which is essential for explaining the QME. Typical thermalization of the Bloch vector leads to an expression for the trace-distance,
\begin{equation}
\mathcal{D}(t)\equiv\mathcal{D}(\hat{\rho}_{A}(t)||\hat{\rho}_{{\rm DE},A})=\frac{1}{2}|\chi(t)|^{2}d,\label{td1}
\end{equation}
where $d=|\vb r(0)-\vb r_\infty|$. This result can be easily generalized to systems with $\dim \mathcal H_A=\mathcal{N}_A,\, 2<\mathcal{N}_A\ll \mathcal{N}$, as long as we use the $\mathcal{N}_A$-level Bloch vector $\vb r$ that satisfies \cite{Kimura2003}
\begin{equation}
    \hat\rho_A(t)=\frac{1}{\mathcal{N}_A}+\frac{1}{2}\sum_{i=1}^{\mathcal{N}_A^2-1}r_i(t)\lambda_i, \quad r_i(t)=\Tr(\hat\rho(t)\lambda_i),
\end{equation}
where $\lambda_i$ ($i=1,\dots, \mathcal{N}_A^2-1$) are the orthogonal generators of $\mathrm{SU}(\mathcal{N}_A)$.  As $\lambda_i$ are valid quantum-mechanical observables, the Bloch vector again evolves according to (\ref{bv}) and we can write
\begin{equation}
    \hat\rho_A(t)=(\hat\rho_A(0)-\hat\rho_{\mathrm{DE},A})|\chi(t)|^2+\hat\rho_{\mathrm{DE},A},
\end{equation}
which after a trivial simplification leads to
\begin{equation}
    \mathcal{D}(\hat{\rho}_{A}(t)||\hat{\rho}_{{\rm DE},A})=\mathcal{D}(\hat{\rho}_{A}(0)||\hat{\rho}_{{\rm DE},A})|\chi(t)|^{2}.
\end{equation}
 
Using this result we see that the decay function, and therefore the presence or lack of QME, is determined by the population distribution $\rho_{0\mu\mu}$. Let $\chi_{i}$ ($i={\rm h},{\rm c}$) correspond to the hot ($\rm h$) and cold ($\rm c$) initial states with density matrices $\hat{\rho}_{i0}$, energy variances $\Delta E_i^2=\qmean{H^2}_{\rho_{i0}}-\qmean{H}^2_{\rho_{i0}}$ and $d_{i}=|\vb r_{i}(0)-\vb r_{i\infty}|$,  $d_{{\rm h}}>d_{{\rm c}}$. As long as $\Delta E_{\rm h}>\Delta E_{\rm c}$ is satisfied, a higher number of states is involved in the relaxation dynamics of the hot state which leads to high-frequency contributions in $|\chi_{\rm h}(t)|^2=\sum_{\mu\nu}\rho_{0\mu\mu}\rho_{0\nu\nu}e^{i(E_\mu-E_\nu)t}$ and a faster decay than $|\chi_{\rm c}(t)|^2$. If the difference is large enough, it may lead to a crossing of the trace-distances. To put this observation on a more rigorous footing, we determine the Mpemba time $\tau$ from the equation $|\chi_{\rm h}(\tau)|^{2}d_{\rm h}=|\chi_{\rm c}(\tau)|^{2}d_{\rm c}$ that requires exact knowledge of $\chi(t)$. However, a general expression for the Mpemba time which does not rely on the exact shape of the decay function can be obtained as long as it is much smaller than the characteristic time of thermalization. We show in Appendix \ref{app:early_time_chi} that within this approximation the early time evolution of the decay function becomes $|\chi(t)|^2\approx e^{-\Delta E^2 t^2}$. In this regime the Mpemba time is determined only by the initial trace-distances and the energy variances according to the formula
\begin{equation}\label{eq:mpemba_time_early}
\tau=\sqrt{\frac{\ln (d_{\rm h}/d_{\rm c})}{\Delta E_{\rm h}^2-\Delta E_{\rm c}^2}}.
\end{equation}
This confirms our earlier claim that the Mpemba effect occurs when the energy variance of the hotter state is larger than that of the colder state, i.e. $\Delta E_{\rm h}>\Delta E_{\rm c}$.

The model of typical thermalization enables us to derive analytical results for the remaining path length and examine the connection between the two Mpemba effects. We find (see Appendix \ref{rml} for more details)
\begin{equation}
R(t)=\frac{\sqrt{d^{2}-|{\vb r_{\infty}}{\times} {\vb d}|^{2}}}{2d}\{\arcsin(\zeta(t))-\arcsin(\zeta(\infty))\},\label{R}
\end{equation}
where 
\begin{equation}
\zeta(t)=\frac{1}{\sqrt{d^{2}-|\vb r_{\infty}{\times} \vb d|^{2}}}\{d^{2}|\chi(t)|^{2}+\vb d\cdot \vb r_{\infty}\}.
\end{equation}
The Uhlmann fidelity of the system state to the stationary state can be found using a standard identity that relates it to the Bloch vectors \cite{Jozsa1994}
\begin{equation}
\mathcal{F}(t)\equiv \mathcal{F}(\hat{\rho}_A(t),\hat{\rho}_{A,\rm{DE}})=\frac{1}{2}(1+\vb r(t)\cdot \vb r_{\infty}+\sqrt{(1-r^{2}(t))(1-r^{2}_{\infty})}).
\end{equation}
For generic initial and final states the two Mpemba effects appear to be unrelated. The case of a maximally mixed final state ($\vb r_{\infty}=0$), however, is special. Then we have $\vb r(t)=\vb r(0)|\chi(t)|^{2}$ and the distance metrics simplify to
\begin{equation}
    R(t)=\frac{1}{2}\mathrm{arcsin}(r_0|\chi(t)|^{2}), \quad \mathcal{F}(t)=\frac{1}{2}(1+\sqrt{1-(r_0|\chi(t)|^{2})^2}).
\end{equation}
In this case both Uhlmann fidelity QME and IQME occur if the condition $r_{0\rm h}|\chi_{\rm h}(\tau)|^{2}=r_{0\rm c}|\chi_{\rm c}(\tau)|^{2}$ is satisfied for some $\tau>0$. In fact, this condition also guarantees QME in the trace-distance. One can explain this situation geometrically in the following way: in the $u=0$ hyperplane (the "equator" of $S^3$) a typically thermalizing Bloch vector moves along a straight line (see \reffig{fig:qme_and_iqme_equivalence} of Appendix \ref{rml}). The trajectory on the state manifold is obtained by orthogonally lifting each point of this line to the surface of the sphere (i.e. by keeping $x,y,z$ fixed and changing $u$ from 0 to $\sqrt{1-r^2}$). The point $\vb r_\infty=0$ is lifted to the "north pole". A line that does not pass through $\vb r_\infty=0$ then becomes (a 3D generalization of) a small circle, perpendicular to the equator, which is not a geodesic. If $\vb r_\infty=0$, then the trajectory becomes a geodesic (a "meridian", which is a great circle). 

\subsection{State-Resolved Relaxation}
\begin{figure}[t]
    \centering
    \includegraphics[width=0.42\textwidth]{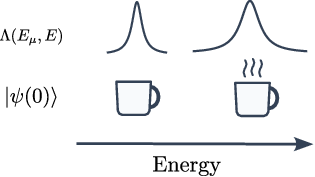}
    \caption{Simplified illustration of the QME mechanism within the framework of state-resolved relaxation. The initial `hotter' or `colder' prepared states overlap with regions that have different associated energy widths $\Gamma_\alpha$. A larger width for hotter states leads to faster relaxation.}
    \label{fig:state_resolved_mpemba_mechanism}
\end{figure}
We assume that the Hamiltonian is $\hat{H}=\hat{H}_{0}+\hat{V}$, where $\hat H_0$ is a reference Hamiltonian (often integrable) and $\hat V$ is a perturbation, which significantly rotates the eigenvectors but is weak enough to preserve the energy levels and the density of states. Usually the unperturbed Hamiltonian is chosen to be $\hat{H}_{0}=\hat{H}_{A}+\hat{H}_{B}$, which acts separately on the spin and on its environment, and $\hat{V}$ describes the interaction between them. The unperturbed eigenstates of $\hat{H}_{0}$ are $|\phi_{\alpha}\rangle=|s\rangle_{A}|k\rangle_{B}$ with corresponding energies $E_{\alpha}$. The eigenstates of the full Hamiltonian thus can be expanded as $|\psi_{\mu}\rangle=\sum_{\alpha}c_{\mu}(\alpha)|\phi_{\alpha}\rangle$. In the Deutsch model $V_{\alpha\beta}$ is taken to be a Gaussian random matrix (an assumption that was later relaxed using a central limit theorem argument in \cite{Dabelow2020}) and the distribution of the eigenvector components $c_\mu(\alpha)$ is investigated \cite{Dabelow2020,Nation2019,Dabelow2020_1,Chorbadzhiyska2026}.  The main result is that in a chaotic quantum system they behave as Gaussian random variables with ensemble average 
\begin{figure*}[t]
    \centering
    \includegraphics{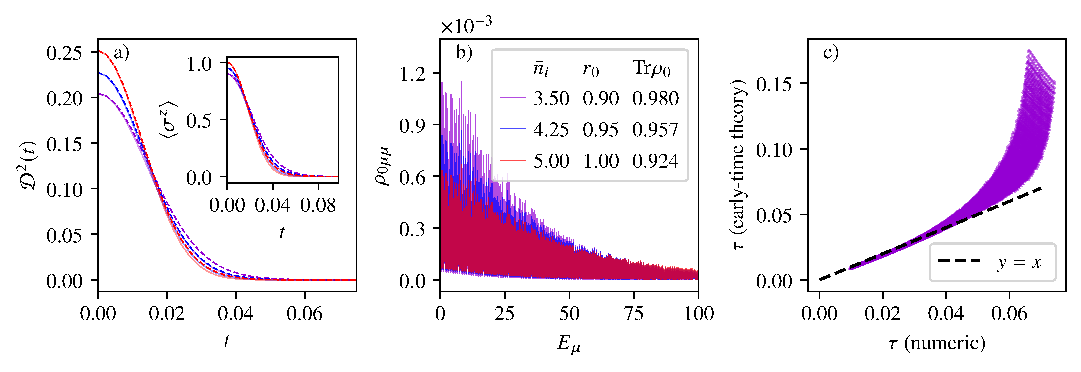}
    \caption{QME in the multimode quantum Rabi model (\ref{mrm}) for an initial state with $\theta=0$, $\phi=0$ and an equal expected number $\bar n_i$ of bosonic excitations in each mode. Here we consider $3$ bosonic modes with Hilbert space cutoff $n_c=19$ for each boson mode. The parameters are set to $\Omega_z=1$, $\omega_1=2.0$, $\omega_{2}=\sqrt{3}\omega_{1}$, $\omega_{3}=\sqrt{29/5}\omega_{1}$, $\Omega_x=0.7$, $\Omega_y=0.4$, $g_1=5.0\sqrt{\omega_1\Omega_z}$, $g_{2}=-g_{1}/\sqrt{2}$, $g_{3}=g_{1}\sqrt{5/58}$. The expressions for $g_{2,3}$, $\omega_{2,3}$ in terms of $g_1,\omega_1$ are motivated by the trapped-ion realization of the multimode Rabi model \cite{James1998}. (a) Squared trace-distance for three different initial states. The dashed lines represent the analytical expression (\ref{td1}) with decay function (\ref{DK1}). (inset) Expectation value of $\sigma_{z}$ for the same states. The dashed lines represent the analytical expression (\ref{bv}). (b) Level populations in the energy eigenbasis for the same states. The indicated traces are calculated numerically and they deviate from one due to the Fock space cutoff. (c) Mpemba time $\tau$ for the multimode quantum Rabi model. We vary $3.5\leq\bar n_i\leq 5.0$ and $0.5\leq r_0\leq 1.0$, with 16 linearly spaced values for each parameter. The other parameters are the same as in Fig. (\ref{fig:spin_boson_D2_sigmaz_rho0}). The vertical axis corresponds to the values calculated from Eq. (\ref{eq:mpemba_time_early}).}
    \label{fig:spin_boson_D2_sigmaz_rho0}
\end{figure*}
\begin{equation}
\mathbb{E}[c_{\mu}(\alpha)c_{\nu}(\beta)]=\delta_{\mu\nu}\delta_{\alpha\beta}\Lambda(\mu,\alpha),
\end{equation}
where $\Lambda(\mu,\alpha)$ is a function of $E_{\mu}-E_{\alpha}$ and is normalized such that $\sum_{\alpha}\Lambda(\mu,\alpha)=\sum_{\mu}\Lambda(\mu,\alpha)=1$ \cite{Deutsch1991,Nation2018}. The typical energy width of $\Lambda(\mu,\alpha)$ is $\Gamma_{\alpha}$ and the derivation is valid as long as $\Gamma_\alpha$ is both much larger than the level spacing and much smaller than the typical energy scale over which the density of states changes. For a weak perturbation the eigenvector overlap has a Lorentzian shape
\begin{equation}
    \Lambda(\mu, \alpha) = \frac{\omega_{0\alpha} \Gamma_\alpha / \pi}{(E_\mu - E_\alpha)^2 + \Gamma_\alpha^2},
\end{equation}
with $\omega_{0\alpha}$ being the local mean level spacing. In Deutsch's approach the widths $\Gamma_{\alpha}$ are considered independent of the unperturbed energies $E_{\alpha}$, so that $\Gamma_{\alpha}=\Gamma=\pi\Tr(\hat V^2)/(\mathcal{N}^2\omega_0)$. However, in a many-body system the density of states and the matrix elements $V_{\alpha\beta}$ may vary across the spectrum and it is more appropriate to use the golden-rule width $\Gamma_{\alpha}=\pi\sum_{\beta}|V_{\alpha\beta}|^{2}\delta(E_{\alpha}-E_{\beta})$. As we will see later on, this is an essential ingredient to the QME mechanism. Keeping $\Lambda(\mu,\alpha)$ general, with a width and shape that do not change significantly with $E_{\alpha}$ on the scale $\Gamma_{\alpha}$, the time evolution of a general local observable $\hat{O}$ corresponding to an initial state $\hat \rho_0=\ket{\phi_\alpha}\bra{\phi_\alpha}$ is given by
\begin{equation}\label{eq:Ot_eigenstate}
    \qmean{\hat O(t)}=(\qmean{\hat O(0)}-\qmean{\hat O}_\infty)|g_\alpha(t)|^2+\qmean{\hat O}_\infty,
\end{equation}
where we have introduced the $\hat H_0$-eigenstate survival amplitude $g_{\alpha}(t)=\sum_{\mu}\Lambda(\mu,\alpha)e^{-i(E_{\mu}-E_{\alpha})t}$ and $\langle\hat{O}\rangle_{\infty}$ is the long-time average value of the observable. In the weak coupling regime $|g_\alpha(t)|^2=e^{-2\Gamma_\alpha t}$, which means that the quantity $(2\Gamma_\alpha)^{-1}$ can be interpreted as a characteristic lifetime. In this work we generalize this result for initial states that include a large number of unperturbed eigenstates with different energies. Under rather general assumptions we find (see Appendix \ref{app:averaged_propagator} for more details)
\begin{equation}
\langle \hat{O}(t)\rangle={\rm Tr}(\hat{G}\hat{\rho}_{0}\hat{G}^{\dag}\hat{O})+\langle \hat{O}\rangle_{\infty}(1-{\rm Tr}(\hat{G}\hat{\rho}_{0}\hat{G}^{\dag})),\label{propagator}
\end{equation} 
where $G_{\alpha\beta}(t)=\delta_{\alpha\beta}g_{\alpha}(t)e^{-i E_{\alpha}t}$ is the averaged propagator. Setting $\hat{O}=\sigma_{i}$, it can be seen that in general the time-evolution of the Bloch vector does not follow a straight line as in the case of the typical thermalization (\ref{bv}). Finally, using (\ref{TDB}) and (\ref{propagator}) the trace-distance becomes
\begin{equation}
\mathcal{D}(\hat{\rho}_{A}(t)||\hat{\rho}_{{\rm DE},A})=\frac{1}{2}\sqrt{\sum_{i}\left({\rm Tr}(\hat{G}\hat{\rho}_{0}\hat{G}^{\dag}\sigma_{i})-r_{i,\infty}{\rm Tr}(\hat{G}\hat{\rho}_{0}\hat{G}^{\dag})\right)^{2}}. \label{TraceDeutsch}
\end{equation}
Already in \refeq{eq:Ot_eigenstate} one can see that this model gives a mechanism for the Mpemba effect -- different eigenstates have different decay functions $|g_\alpha(t)|^2$ due to the dependence of $\Gamma_\alpha$ on $\alpha$. Therefore, QME may occur when the hotter eigenstate has a larger golden-rule width, see \reffig{fig:state_resolved_mpemba_mechanism}. In the more general case described by \refeq{TraceDeutsch}, the evolution toward the stationary state is faster if the initial eigenstate populations $\rho_{0\alpha\alpha}$ are higher in regions of larger $\Gamma_\alpha$. 

\begin{figure*}[t]
    \centering
    \includegraphics{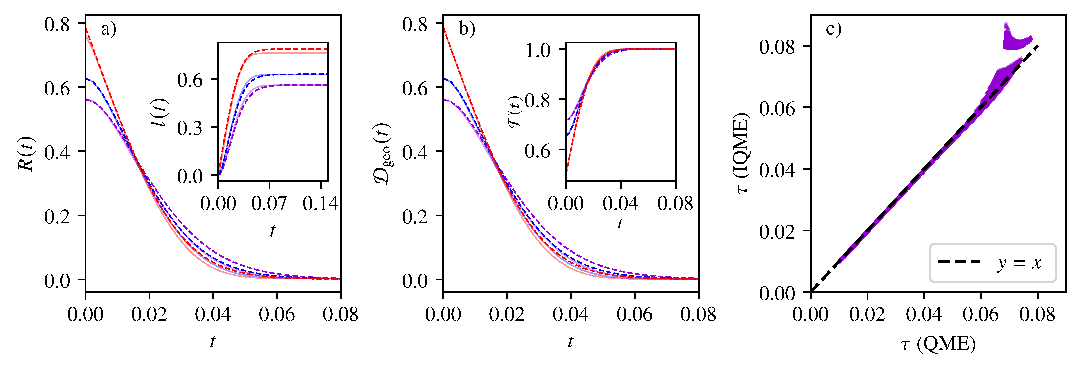}
    \caption{IQME for the same initial state and model parameters as in Fig. \ref{fig:spin_boson_D2_sigmaz_rho0}. (a) Remaining distance along the trajectory. The dashed lines correspond to the analytical expression (\ref{R}). (inset) Distance traveled along the trajectory. (b) Geodesic distance. The dashed lines correspond to the analytical expression (\ref{geo}) and the inset shows the Uhlmann fidelity. (c) Comparison of the Mpemba times for the QME and the IQME for the same setup as in Fig. \ref{fig:spin_boson_D2_sigmaz_rho0}. The horizontal axis corresponds to $\tau$ determined numerically from the trace-distance, while the vertical axis corresponds to the remaining path length. The slight deviations from equality occur only at large times, when the system fluctuates slightly around its stationary state and produces Mpemba-like crossings.}
    \label{fig:spin_boson_iqme_plots}
\end{figure*}

\subsection{Comparison}
Now we address the question of what types of systems, observables and initial states are admissible in each model. Since the mechanism underlying the QME differs for each of the two thermalization models considered above, it is necessary to understand the conditions under which we expect these two approaches to be applicable. The two approaches give strictly identical results only when the initial state is an eigenstate of $\hat H_0$ ($\chi(t)=\Tr(\ket{\phi_\alpha}\bra{\phi_\alpha}e^{i\hat H t})=\sum_\mu c_\mu^2(\alpha)e^{iE_\mu t}$ has the same absolute magnitude as $g_\alpha(t)$). Typical thermalization completely randomizes the eigenvectors, which destroys any information about the spatial structure of the Hamiltonian and therefore it cannot describe relaxation due to transport. Moreover, only "fast" relaxation processes are admitted -- the predicted characteristic thermalization time is $\mathcal{O}(\Delta E^{-1})$, which is of the same order of magnitude as the Mandelstam-Tamm quantum speed limit $\tau_{\rm{MT}}=\pi/(2\Delta E)$  \cite{Deffner2017} and the Zeno time $\tau_{\rm Z}=1/\Delta E$ \cite{Facchi2008}.
The question of integrability is more subtle, as there exists an alternative derivation with the same final result that also applies to some systems with a non-thermal stationary state \cite{Balz2017}. This is contrary to the state-resolved relaxation approach, which predicts ETH-like properties of observable matrix elements that lead to an equivalence between diagonal and microcanonical averages. Moreover, only the interaction $\hat V$ is randomized and the predicted timescales are of the order of the golden-rule time $\Gamma_\alpha^{-1}$ associated with it.

Regarding the observables, all local observables (and in particular, the Pauli matrices) satisfy the requirements of both models for sparsity and smoothness. More elaborate discussions can be found in \cite{Reimann2016,Nation2019} and in the supplemental material of \cite{Dabelow2020}.
Finally, we address the question of initial states. Eigenstates of the full Hamiltonian $\hat H$ have trivial evolution, so in all derivations one has in mind initial states with low inverse participation ratio in the eigenbasis. A further subtlety is present in the typical thermalization model -- as outlined in Appendix \ref{TT}, the derivation of \refeq{bv} relies on a lemma stating that small changes in the populations $\rho_{0\mu\mu}$ induce only a small change in observable evolution. This is used to bundle states in approximately degenerate subspaces of equal probability. Such a procedure is compromised if $\rho_{0\mu\mu}$ has isolated "spikes" of high probability, the smoothing of which would incur a large error.

\begin{figure*}[t]
    \centering
    \includegraphics{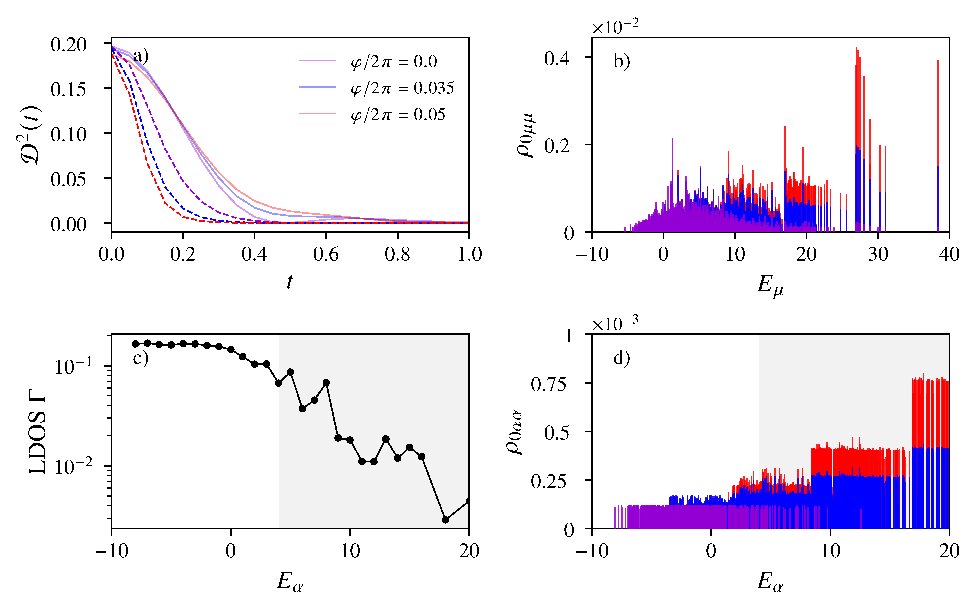}
    \caption{(a) Squared trace-distance as a function of time in the Ising model for a chain of $N=14$ spins, with the initial state prepared in a coherent spin state, as defined in Eq. (\ref{ps}). The subsystem consists of a single spin $N_A=1$ located at site (6). The Hamiltonian parameters are $B_x^1=0.1$, $B_x^N=0.5$, $B_x=0.3$, $B_z=0.2$, $J_0=1$, $\alpha=0.9$. The dashed line denotes the typicality analytical expression (\ref{td1}). (b) Initial state population $\rho_{0\mu \mu}$ as a function of the eigenenergies $E_\mu$ for different initial states. (c) Energy-dependent LDOS half-width $\Gamma$ of the dressed unperturbed states as a function of their unperturbed energies $E_{\alpha}$. The shaded region indicates $E_{\alpha}>4$. (d) Initial state overlap weights $\rho_{0\alpha \alpha}$ as a function of the unperturbed energies $E_{\alpha}$ for different initial states.}
    \label{fig:Ising1}
\end{figure*}

\section{Numerical Results}\label{n}
\begin{figure*}[t]
    \centering
    \includegraphics{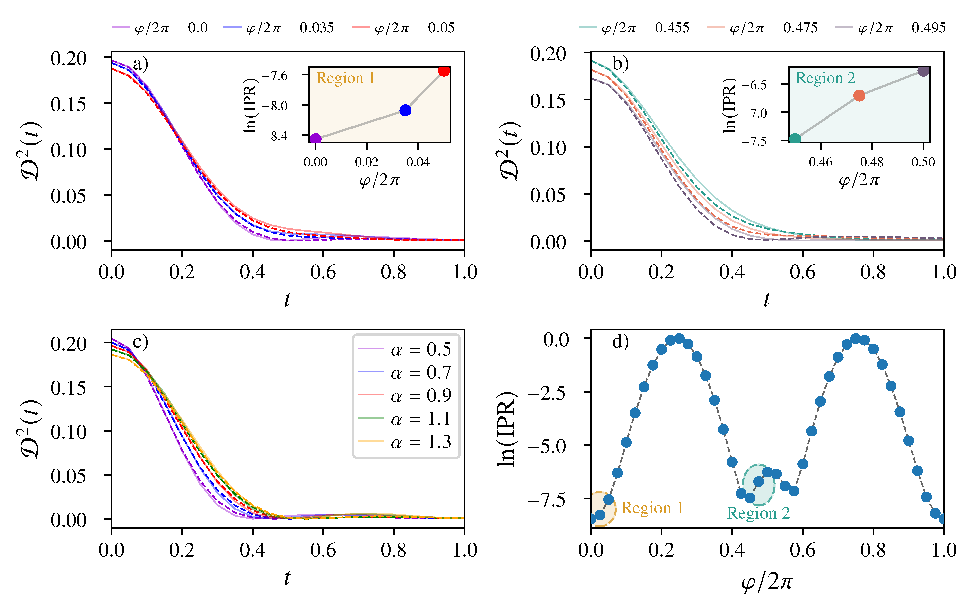}
    \caption{(a) Squared trace-distance as a function of time for different initial CSS, comparing the numerical results with the analytical predictions obtained from the state-resolved relaxation expression (\ref{TraceDeutsch}). (b) The same but for Region 2. (c) Squared trace-distance for the initial state with $\varphi/2\pi=0$, for different interaction exponents $\alpha$. (d) The natural logarithm of the inverse participation ratio (IPR) as a function of the initial state angle $\varphi/(2\pi)$, highlighting the different regions of IPR growth discussed in the text.}
    \label{fig:Ising2}
\end{figure*}

\subsection{Multimode quantum Rabi model}
To test the analytical predictions we first consider a multimode quantum Rabi model in which a single spin is coupled to $n$ bosonic modes through dipolar couplings. Hence the subsystem $A$ is represented by the spin system and the quantum many-body bath system $B$ by the $n$ bosonic modes. The Hamiltonian is given by 
\begin{equation}
\hat{H}=\sum_{i=1}^{n}\omega_{i}\hat{a}_i^\dagger \hat{a}_i+\sum_{\alpha=x,y,z}\Omega_\alpha \sigma_{\alpha}+\sigma_{x}\sum_{i=1}^{n}g_i(\hat{a}_i^\dagger+\hat{a}_i).\label{mrm}
\end{equation}
Here $\hat{a}^{\dag}_{i}$ and $\hat{a}_{i}$ are creation and annihilation operators of boson excitations in the $i$th mode with frequency $\omega_{i}$. The spin system interacts with external fields of frequency $\Omega_{\alpha}$. The interaction between the spin and the $i$th boson mode is quantified by the coupling strength $g_{i}$. The emergence of thermalization in (\ref{mrm}) has been studied experimentally using trapped ions, with increasing complexity, including higher-order nonlinearities in the spin-boson interaction \cite{Clos2016}. The realization of the multimode quantum Rabi model has been considered also in the context of cavity and circuit quantum electrodynamics \cite{Munoz2018,Gely2017,Roth2019}. 

In order to observe QME we choose the initial state of the system to be $\hat{\rho}_{0}=\hat{\rho}_{A}\otimes \hat{\rho}_{1}\otimes\ldots\otimes \hat{\rho}_{n}$, where the spin system is prepared in the state $\hat{\rho}_A(0)=\frac{1}{2}(1+\vb r_0\cdot \bm \sigma)$, parametrized by the spherical coordinates $(r_0,\theta,\phi)$ of the Bloch vector $\vb r_{0}=r_{0}(\sin(\theta)\cos(\phi),\sin(\theta)\sin(\phi),\cos(\theta))$. The boson modes are prepared in thermal states $\hat{\rho}_{i}=e^{-\beta_{i}\omega_{i}\hat{a}^{\dag}_{i}\hat{a}_{i}}/Z_i$ with inverse temperature $\beta_{i}$. Instead of the inverse temperatures $\beta_i$ we will specify the states of the bosonic modes by their initial occupation number $\bar n_i=\langle \hat{a}_i^\dagger \hat{a}_i\rangle$ with higher temperature corresponding to a higher number $\bar n_{i}$. This choice of the initial state is motivated by its experimental relevance \cite{Clos2016} and its low purity, which is expected to reduce finite-size effects and lead to good agreement with the predictions of typical thermalization. It is also convenient from a computational point of view because it naturally gives a small weight to states near the numerical Fock space cutoff. Regarding our second random matrix model, the function $\Lambda(\mu,\alpha)$ turns out to have too high a characteristic width $\Gamma_\alpha$  which, combined with the strongly energy-dependent density of states of the system, precludes us from applying the state-resolved relaxation approach. For a more detailed discussion supported by numerics we refer the reader to Appendix \ref{app:deutsch_fails_for_spin_boson}.

Fig. \ref{fig:spin_boson_D2_sigmaz_rho0}(a) shows the time evolution of the squared trace-distance for three different initial states. The initial trace-distance from equilibrium of the spin subsystem is controlled by $r_0$, while $\bar n_i$ strongly influences $\rho_{0\mu\mu}$.  For our particular choice of states, when the initial trace-distance is higher (large $r_0$), the energy distribution is wider (large temperature) and we observe Mpemba crossings, just as expected from our earlier discussion. We also compare the exact results with the analytical expression (\ref{td1}) with decay function (\ref{DK1}) and observe good quantitative agreement. In Fig. \ref{fig:spin_boson_D2_sigmaz_rho0}(b) we show $\rho_{0\mu\mu}$ as a function of $E_{\mu}$ and see that for an initial state with higher occupation number the probability distribution is indeed broader, involving higher-energy states in $\chi(t)$ and causing faster relaxation to equilibrium as required for the QME. In our case $r_x(t)\approx r_y(t)\approx 0$ and instead of using the trace-distance measure one can observe QME-like behaviour by simply detecting the time evolution of a single component of the Bloch vector, $r_{z}(t)$, as can be seen from the inset of Fig. \ref{fig:spin_boson_D2_sigmaz_rho0}(a). This is because under typical thermalization the Bloch vector moves along a straight line and when $\vb r_\infty\approx 0$ a state that is initially directed along the $z$-axis keeps its direction throughout the whole evolution.

In Fig. \ref{fig:spin_boson_D2_sigmaz_rho0}(c) we show the comparison of the exact value of the Mpemba time with the analytical expression (\ref{eq:mpemba_time_early}). We vary the initial state through successive changes of $r_{0}$ and $\bar{n}_{i}$. At small $t$, the numerical points follow the theoretical prediction, while at larger times many different numerical points correspond to the same theoretical estimate. This can be attributed to the fact that in this regime $\chi(t)$ is not uniquely determined by the energy variance and higher-order cumulants affect the dynamics. We could also argue that these deviations are irrelevant to the Mpemba effect, as they begin at $\tau\sim 0.04$, which is close to the characteristic equilibration time.

Fig. \ref{fig:spin_boson_iqme_plots} displays numerical simulations of the quantities relevant to IQME for the same initial state and model parameters as in Fig. \ref{fig:spin_boson_D2_sigmaz_rho0}. In Fig. \ref{fig:spin_boson_iqme_plots}(a) (inset) we plot the exact result for the path length compared with the analytical result (see Appendix \ref{rml}). The state with higher initial temperature traverses a longer path and reaches its long-time value in a shorter time. This is a quantum analog of the classical brachistochrone problem. Consequently, the remaining path lengths reveal crossing and emergence of IQME, as is shown in Fig. \ref{fig:spin_boson_iqme_plots}(a). We also study the QME using the geodesic distance of the Bures metric (\ref{geo}) as a figure of merit. In this physical setup the stationary state of the spin has very low purity ($|\vb r_\infty|\ll 1$), which makes IQME and QME approximately equivalent. This is clearly visible in the comparison of numerically obtained QME and IQME crossing times in Fig. \ref{fig:spin_boson_iqme_plots}(c).

\subsection{Long-range transverse Ising chain}
The next example which we consider is the Ising model with long-range spin-spin coupling and broken ${\rm U}(1)$ and reflection symmetries. The Hamiltonian is given by
\begin{eqnarray}
&&\hat{H}=\hat{H}_0+\hat{V},\notag\\
&&\hat{H}_0=\sum_{i<j}^{N}J_{ij}\sigma^{x}_{i}\sigma^{x}_{j}+B_z\sigma^{z}_{o}+B_x\sum_{i=2}^{N-1}\sigma^{x}_{i}+B_x^1 \sigma^{x}_{1}+B_x^N \sigma^{x}_{N},\notag\\
&&\hat{V} = B_z \sum_{\substack{i=1 \\ i\neq o}}^{N} \sigma_i^z,
\end{eqnarray}
where $J_{ij}=J_{0}/|i-j|^{\alpha}$ is a long-range coupling strength  between spins $i$ and $j$ with tunable exponent $\alpha$, and $B_z$, $B_x$ are effective longitudinal and transverse fields, respectively, along with the boundary fields $B_x^1$ and $B_x^N$ which break the reflection symmetry. The index "$o$" indicates the observable spin.  
The bath-fields along the $z$-axis act as a perturbation $\hat{V}$.
This model has been experimentally realized on various quantum-optical platforms including for example trapped ions  \cite{Kim2009,Kim2010,Jurcevic2014,Kranzl2022}, polar molecules \cite{Yan2013} and nitrogen vacancy (NV) centers \cite{Zhou2020}. In the absence of the symmetry-breaking fields $B_{x}=0$ and $B^{1,N}_{x}=0$ as well as in the limit of a large field $B_{z}\gg J_{0}$ the model exhibits emergent ${\rm U}(1)$ symmetry. In such a limit, the QME related to the symmetry restoration was discussed in Ref. \cite{Hallam2026}.

We assume that the system is initially prepared in a pure coherent spin state (CSS)
\begin{equation}
|\psi_0\rangle=\bigotimes_{i=1}^{N} \bigg[
\cos\left(\frac{\varphi}{2}\right)\left|\downarrow\right\rangle_i
+
\sin\left(\frac{\varphi}{2}\right)\left|\uparrow\right\rangle_i \bigg]. \label{ps}
\end{equation}
Then the system subsequently evolves unitarily according to the full Hamiltonian $\hat{H}$. In Fig. \ref{fig:Ising1}(a) we show the squared trace-distance for different initial CSS, chosen from Region 1 of Fig. \ref{fig:Ising2}(d), where the QME is observed and the initial state has the smallest inverse participation ratio (IPR) given by $\sum_{\mu}\rho^{2}_{0\mu\mu}$. The dashed lines show the analytical prediction from the typical thermalization scenario and one observes a significant discrepancy between those predictions and the numerical results, with the analytical approach also failing to reproduce the correct relaxation ordering.

We attribute this discrepancy to the form of the initial state populations in the energy eigenbasis $\rho_{0\mu\mu}$, which govern the form of the decay predicted by Eq. (\ref{td1}). As illustrated in Fig. \ref{fig:Ising1}(b), these populations exhibit pronounced, sharp spikes rather than a smooth distribution over the energy eigenstates. Such irregularities violate the smoothness assumptions underlying the derivation of the typicality result (see Appendix \ref{TT}), thereby limiting the applicability of the typicality-based description. This demonstrates that a small IPR, although indicative of a broadly distributed initial state, is not by itself sufficient to ensure the validity of the typicality approximation. 

We now investigate the mechanism of the QME in the framework of state-resolved relaxation. As discussed in Sec. \ref{RMT_O}, the trace-distance is governed by the decay functions $|g_{\alpha}(t)|^2$ whose dynamics are determined by the typical energy width $\Gamma_{\alpha}$ of each unperturbed state in the eigenbasis of the full Hamiltonian. We extract the spreading width by averaging the local density of states (LDOS) distributions of dressed eigenstates $\rho_{\alpha}(\omega)=\sum_{\mu{}}\Lambda(\mu, \alpha)\delta(\omega-(E_\mu-E_\alpha))$ within narrow energy windows and fitting the resulting distributions to Lorentzians. This energy-window averaging reduces fluctuations between individual eigenstates and provides a stable estimate of the energy-dependent spreading width. In Fig. \ref{fig:Ising1}(c) we plot the LDOS half-width $\Gamma$ of the dressed unperturbed states against their energies and observe that it decreases for energies $E_{\alpha}>4$. This energy dependence has important consequences for the relaxation dynamics. In particular, an analysis of the overlaps of the initial state with the unperturbed eigenstates $|f_\alpha|^2=|\langle\psi_0|\varphi_{\alpha}\rangle|^2$ shown in Fig. \ref{fig:Ising1}(d) reveals that tilted states redistribute their spectral weight toward energies above the $E_{\alpha}=4$ threshold. Thus, a larger fraction of their weight is associated with unperturbed states characterized by narrower spreading widths and, consequently, slower decay functions. This fact is further supported by Fig. \ref{fig:Ising2}(a), which shows the same three angles $\varphi/2 \pi$ $\in$ $\{0,0.035,0.05\}$, plotted against the squared trace-distance derived from expression (\ref{TraceDeutsch}), where one sees very good agreement with the numerics, meaning that the energy-dependent decay correctly reproduces the QME ordering.

We note here that a decrease in the spreading of the initial state over the $\hat{H}$ eigenstates (i.e. IPR growth) does not necessarily translate into a slower decay toward equilibrium. The focus so far was on Region 1 where this was true, but in Region 2 the behavior is reversed: the decay dynamics follow the ordering of the IPR, rather than exhibiting a Mpemba crossing. In particular, for initial states with angles $\varphi/2\pi \in \{0.455,0.475,0.495\}$ the relaxation becomes progressively slower as the IPR increases, as shown in Fig. \ref{fig:Ising2}(b) and the relaxation dynamics is still correctly captured by the state-resolved relaxation approach. This behavior stems from how the initial state populations in the unperturbed basis, $\rho_{0\alpha\alpha}$, shift with the angle: in Region 1, increasing the angle (and hence the IPR) weights unperturbed eigenstates with narrower local density of states widths, whereas in Region 2 it shifts weight toward broader-width states.

To further examine the validity of this framework across different interaction regimes, we compare the predictions of Eq. (\ref{TraceDeutsch}) for the same initial state while varying the interaction exponent $\alpha$ and therefore transitioning from short-range to long-range interactions. Fig. \ref{fig:Ising2}(c) shows the squared trace-distance for the initial state angle $\varphi/2\pi=0$ and several values of $\alpha$. As expected, increasing the range of the interactions between the spins from short-range to long-range by decreasing the value of $\alpha$ leads to a faster relaxation toward equilibrium. Importantly, the propagator-based expression reproduces the decay profiles across all considered interaction regimes, capturing the changes in the relaxation timescale as the interaction range is varied. This agreement indicates that the state-resolved relaxation description is not restricted to a particular interaction range.

Finally, we wish to note that the regions of spikes which we observe in the energy level population distribution become less prominent when the initial state is taken to be a mixed spin state. This choice more closely resembles the initial-state conditions considered in the multimode quantum Rabi model, where the typicality approach provides a good description of the dynamics.

\section{Discussion and outlook}\label{D}
In this work we have demonstrated two distinct analytical RMT descriptions for the QME in isolated quantum systems without global symmetries. The first framework is built around the \textit{typical thermalization} scenario, which averages the eigenvectors of the Hamiltonian over the unitary group $\mathrm{U}(\mathcal{N})$ and introduces a decay function, dependent on the initial energy level population. In the second framework, referred to as \textit{state-resolved relaxation}, the relaxation to equilibrium is determined by the energy width of the unperturbed states in the eigenbasis of the full Hamiltonian and the initial state overlap weights. Both descriptions have been put to a numerical test using spin models exhibiting differing thermalization regimes: fast thermalization in the multimode quantum Rabi model, well described by the typical thermalization approach and a diffusive regime in the long-range transverse Ising model, well described by the state-resolved relaxation approach. Both models provide viable experimental platforms for probing thermalization in isolated quantum systems \cite{Clos2016,Monroe2016}, making them natural candidates for an experimental QME study. The typical thermalization framework also facilitates the analytical determination of the Mpemba time with an early time approximation of the decay function, as well as a study on the connection between the QME and IQME. Additionally, we show that the initial state populations in the unperturbed basis in the state-resolved relaxation framework can serve as an indicator for a possible emergence of QME. An open question remains as to whether a more general RMT model can cover all possible relaxation regimes and thus a broader class of isolated systems.

\section*{Acknowledgments}
Y.M.Y., V.P.P., and P.A.I. acknowledge the use of the computational resources provided by the PHYSON HPC cluster. C.N acknowledges the support of the UK government Department for Business, Innovation, Science and Trade (BIST) through the UK National Quantum Technologies Programme.

\begin{appendix}

\section{Typical Thermalization}\label{TT}

For the convenience of the reader, here we briefly summarize the main points in the derivation of the typical thermalization model, following closely the original articles \cite{Reimann2016,Reimann2019}. We consider a quantum system with Hamiltonian $\hat{H}$ that acts on a Hilbert space $\mathcal{H}=\mathcal{H}_{A}\otimes \mathcal{H}_{B}$ (${\rm dim}\mathcal{H}=\mathcal{N}\gg 1$), where $A$ is a single spin system and $B$ is a finite-size quantum many-body bath. Let $\hat O(t)=e^{i\hat H t}\hat Oe^{-i\hat H t}$ be an observable in the Heisenberg picture with expectation value $\qmean{\hat O(t)}=\Tr(\hat \rho_0 \hat O(t))$. We begin the derivation with two lemmas that allow us to adjust the initial state and the Hamiltonian without significantly altering the evolution of the system \cite{Reimann2019}. The first allows us to slightly change initial energy level populations $\rho_{0\mu\mu}$ such that,
\begin{equation}\label{eq:first_lemma}
    |\qmean{\hat O(t)}_{\hat\rho_0}-\qmean{\hat O(t)}_{\hat{\tilde{\rho_0}}}|\leq \Delta_O\sqrt{\sum_\mu|\rho_{0\mu\mu}-\tilde \rho_{0\mu\mu}|},
\end{equation}
where $\Delta _O$ is the spectral range of $\hat O$, defined as the difference between its largest and smallest eigenvalues.
The second lemma states that we can adjust the eigenenergies of the system, i.e. calculate the evolution generated by $\hat{\tilde H}=\sum_\mu \tilde E_\mu|\psi_{\mu}\rangle\langle\psi_{\mu}|$ with $|\psi_{\mu}\rangle$ unchanged, namely
\begin{equation}
    |\qmean{\hat O(t)}_{\hat H}-\qmean{\hat O(t)}_{\hat{\tilde H}}|\leq \Delta_O\frac{|t|}{t_{\rm max}},\, t_{\rm max}=\frac{1}{\max_{\mu}|E_\mu-\tilde E_\mu|}.
\end{equation}
The results above are exact, in the sense that no random matrix theory is involved in their derivation. 

From now on we assume that $\rho_{0\mu\mu}$ has a finite support in a sense that all probabilities outside of a fixed energy window are identically zero. Even if this is not the case, we can achieve it using the first lemma without introducing a substantial error. This is the active Hilbert space, containing energy levels $\mu\in I=\{1,\dots,\mathcal{N}\}$, and states outside of it do not contribute to the dynamics (see the supplementary material of \cite{Reimann2016}). $I$ is further partitioned into $\mathcal{M}\gg 1$ disjoint sets $I_1,\dots,I_\mathcal{M}$, such that the total probability of each set $p_k=\sum_{\mu\in I_k} \rho_{0\mu\mu}=\frac{1}{\mathcal{M}}$ is equal for all $I_k$. $\mathcal{M}$ needs to be large, as it is the dimension of the unitary matrix that will be declared random later in the calculations. For a discrete spectrum, this is, generically, not exactly possible -- the best possible split into $\mathcal{M}$ intervals would give slightly different $p_k$. This can, however, be fixed by invoking the first lemma again and adjusting the probabilities $\rho_{0\mu\mu}$ within each interval slightly so that their sum matches $\frac{1}{\mathcal{M}}$. While this approach sounds universally applicable, it is impossible to implement if $\rho_{0\mu\mu}$ has an isolated large "spike" of probability $\rho^{\rm{spike}}_{0\mu\mu}\gg 1/\mathcal{M}$, which needs to be adjusted to less than $\frac{1}{\mathcal{M}}$. According to (\ref{eq:first_lemma}), such a spike incurs an error of about $\Delta_O\sqrt{\rho^{\rm{spike}}_{0\mu\mu}}$.

We will assume that the active Hilbert space is situated in the part of the spectrum that is dense so that we consider initial states that have a small overlap with the spectral edges. For many-body systems, in this part of the spectrum $E_\mu$ is typically a quasicontinuous function of $\mu$ and for $\mathcal{M}\gg 1$ each interval $I_k$ contains eigenstates with practically the same energy. Thus we can simplify the Hamiltonian by making the spaces $I_k$ degenerate. More concretely, we define $\tilde E_\mu=E_k'$ for all $\mu\in I_k$ and the adjusted Hamiltonian is $\hat{\tilde{H}}=\sum_{k=1}^\mathcal{M}\sum_{\mu\in I_{k}}E_k'|\psi_{\mu}\rangle\langle\psi_{\mu}|$.

For simplicity we consider a pure initial state $\hat\rho_0$. It can be shown that in this case the modified initial state is also pure, $\hat{\tilde{\rho_0}}=\ket{\tilde\psi_0}\bra{\tilde\psi_0}$, where $\ket{\tilde\psi_0}=\sum_{\mu\in I}c_\mu|\psi_{\mu}\rangle$. Knowing that the whole active Hilbert space is split into degenerate eigenspaces of $\hat{\tilde{H}}$, it makes sense to introduce the normalized projections of $\ket{\tilde\psi_0}$ on each eigenspace
\begin{equation}
    \ket{\psi_k}=\frac{1}{\sqrt{p_k}}\sum_{\mu\in I_k}c_\mu|\psi_{\mu}\rangle,\quad \braket{\psi_k}{\psi_l}=\delta_{kl}.
\end{equation}
By direct calculation one can show that
\begin{equation}\label{eq:O_t_in_energy_eigenbasis}
    \qmean{\hat{O}(t)}=\sum_{kl=1}^\mathcal{M} \tilde\rho_{0kl}O_{lk}e^{i(E_l'-E_k')t},
\end{equation}
where all matrix elements are taken between the projections of the initial state, e.g. $O_{lk}=\mel{\psi_l}{\hat O}{\psi_k}$ and $\tilde\rho_{0kl}$ has the standard properties of a density matrix. Let $\ket{\phi_a},a=1,\dots,\mathcal{M}$ be a fixed set of vectors, obtained by acting on the $\ket{\psi_k},k=1,\dots,\mathcal{M}$ with some $T\in\mathrm{U}(\mathcal{M})$, where $T_{ak}=\braket{\phi_a}{\psi_k}$.
Rewriting (\ref{eq:O_t_in_energy_eigenbasis}), we get
\begin{equation}
    \qmean{\hat{O}(t)}=\sum_{\chi_{1}\chi_{2}=1}^{\mathcal{M}} \sum_{abcd=1}^{\mathcal{M}} \rho_{0ab} O_{cd} e^{i E^{\prime}_{\chi_1} t} e^{-i E^{\prime}_{\chi_2} t} T_{b\chi_1} T_{d\chi_2} T_{c\chi_1}^* T_{a\chi_2}^*.
\end{equation}
In generic non-integrable systems the matrix $T$ can be modeled as a representative of a Haar ensemble (unitary matrices, distributed uniformly with respect to the Haar measure). In the $\mathcal{M}\to\infty$ limit $\qmean{O(t)}$ turns out to be a self-averaging quantity, which can be calculated by replacing the product $T_{b\chi_1} T_{d\chi_2} T_{c\chi_1}^* T_{a\chi_2}^*$ with its expectation value, which is found by the Weingarten integral \cite{Collins_2022}
\begin{align}
\int_{\rm{U}(\mathcal{M})} \dd T\,&T_{b\chi_1} T_{d\chi_2} T_{c\chi_1}^* T_{a\chi_2}^*= \nonumber \\ &=\frac{\left(\mathcal{M}-\delta_{\chi_1\chi_2}\right) \delta_{bc}\delta_{da} + \left(\mathcal{M}\delta_{\chi_1\chi_2} - 1\right) \delta_{ba}\delta_{cd}}{\mathcal{M}\left(\mathcal{M}^2 - 1\right)}.
\end{align}
Using that the time-evolution of the observable is given by
\begin{equation}
    \qmean{\hat O(t)}=(\qmean{\hat{O}(0)}-\qmean{\hat{O}}_{\rm{DE}})|\chi(t)|^2+\qmean{\hat{O}}_{\rm{DE}}, \quad\chi(t)=\frac{1}{\mathcal{M}}\sum_{k=1}^{\mathcal{M}} e^{iE_k't}.
\end{equation}
By again invoking the two lemmas, $\chi(t)$ can be shown to approximately equal the expression in the main text, namely $\chi(t)=\Tr(\hat\rho_0e^{i\hat Ht})$. An estimate for the error introduced by the Haar averaging is given by the expectation of the ensemble fluctuations
\begin{equation}
    \mathbb{E}_{\rm{U}(\mathcal{M})}[\xi^2(t)]=\mathcal{O}\qty(\frac{\Delta_O^2\Tr\hat{\tilde{\rho_0}}^2}{\mathcal{M}}),\quad\xi(t)=\qmean{O(t)}-\mathbb{E}_{\rm{U}(\mathcal{M})}[\qmean{O(t)}],
\end{equation}
which vanishes in the $\mathcal{M}\to\infty$ limit provided that the observable spectral range does not increase too rapidly with $\mathcal{M}$. In our case $O=\sigma_i$ and $\Delta_O=2$. Finally, we quote without proof the result that the final answer is valid not only for pure states, but also for highly mixed states. 

In principle, we could have omitted the step of adjusting the initial state and the Hamiltonian. Then we would again have to average (\ref{eq:O_t_in_energy_eigenbasis}), but with $\mathcal{M}=\mathcal{N}$ and the matrix elements are taken between the Hamiltonian eigenstates $|\psi_{\mu}\rangle$. This leads to the same formula for the evolution, but with $\chi(t)$ replaced by $\omega(t)=\Tr(e^{i\hat Ht})$, which is independent of $\hat\rho_0$. However, an obvious inconsistency arises if we take the observable to be $\hat{O}=\ket{\psi_0}\bra{\psi_0}$, which evolves according to $\qmean{\hat{O}(t)}=|\braket{\psi(t)}{\psi_0}|^2=|\chi(t)|^2\neq|\omega(t)|^2$.

\section{Early-Time Approximation of $\chi(t)$} \label{app:early_time_chi}
Mathematically, we can think of the eigenenergies $E_\mu$ as the values taken by a discrete random variable $E$. Then $\rho_{0\mu\mu}$ is the probability for the realization of each eigenvalue and $\chi(t)=\qmean{e^{i\hat{H}t}}_0\equiv \Tr(\hat{\rho}_0e^{i\hat{H}t})$ is essentially the characteristic function $\mathbb{E}[e^{iEt}]$ of the probability distribution that we just constructed. Then, by definition, $\ln\chi(t)$ is the cumulant-generating function 
\begin{equation}
    \ln \chi(t)=\sum_{n=1}^\infty\frac{(it)^n}{n!}\kappa_n,
\end{equation}
where $\kappa_n$ are the cumulants. To simplify the notation, we make the trivial shift $\hat{H}\to \hat{H}-\qmean{\hat{H}}_0$, which changes $\chi(t)$ only by a phase factor that does not affect the dynamics and can be safely omitted. Then for the decay kernel we obtain
\begin{align}
    \ln |\chi(t)|^2=\ln\chi(t)+\ln\chi(-t)=\sum_{n=1}^\infty\frac{(it)^n}{n!}(1+(-1)^n)\kappa_n= \nonumber\\ =\sum_{n=1}^\infty\frac{(-1)^nt^{2n}}{(2n)!}2\kappa_{2n}
    =-\kappa_2t^2+\frac{\kappa_4}{12}t^4+\mathcal{O}(t^6),
\end{align}
with $\kappa_2=\qmean{\hat{H}^2}_0\equiv\Delta E^2$, $\kappa_4=\gamma_2\Delta E^4$ and $\gamma_2$ being the excess kurtosis. We can truncate the expansion to $t^2$ as long as the $t^4$ term is negligible, which is equivalent to the condition
\begin{equation}
    t\ll\sqrt{12\frac{\kappa_2}{|\kappa_4|}}=\frac{1}{\Delta E}\sqrt{\frac{12}{|\gamma_2|}}\sim\mathcal{O}\qty(\frac{1}{\Delta E}).
\end{equation}
Exponentiation of both sides leads to the result mentioned in the main text, which can also be found in \cite{Nakazato1996}. This approximation is much better than directly taking the Taylor expansion of $|\chi(t)|^2$ (which at long times tends to negative infinity rather than to 0) and becomes exact for Gaussian $\rho_{0\mu\mu}(E)$, as the $n>2$ cumulants of a Gaussian distribution are identically zero.

\section{Derivation of the Remaining Path Length}\label{rml}

\begin{figure}[t]
\centering
\includegraphics{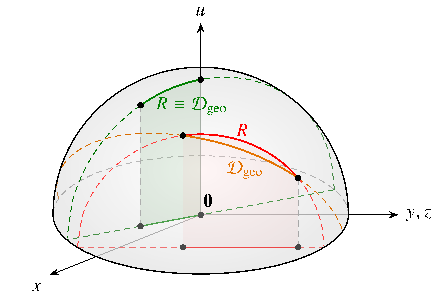}
\caption{Illustration of the case when QME and IQME are equivalent. The red arc is the evolution of a generic typically thermalizing Bloch vector, while the green one shows the special case $\vb r_\infty=\vb 0$.}
    \label{fig:qme_and_iqme_equivalence}
\end{figure}
\begin{figure*}[t]
    \centering
    \includegraphics[width=\textwidth]{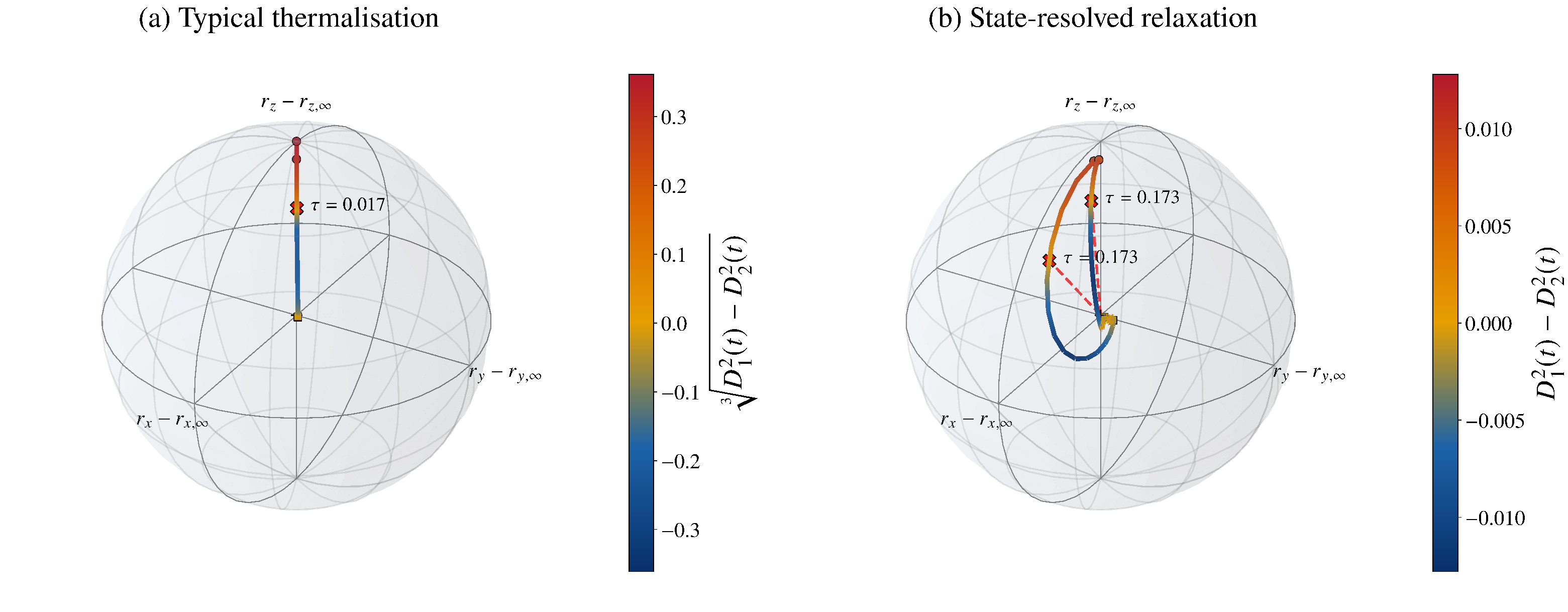}
    \caption{Bloch vector trajectories in the two models studied. Color encodes the signed difference in squared trace-distances, $\Delta D^2(t) = D_1^2(t) - D_2^2(t)$, centered at zero, and cross markers ($\times$) indicate the Mpemba crossing time $\tau$. (a) Multimode quantum Rabi model for initial states with $\{\bar{n}_1 = 5.00, r_{0,1} = 1.00\}$ and $\{\bar{n}_2 = 3.50, r_{0,2} = 0.90\}$. The color bar displays $\sqrt[3]{\Delta D^2(t)}$ to stretch small differences near $\Delta D^2 = 0$, giving higher color contrast around the zero crossing. The trajectories follow straight lines according to Eq. (\ref{bv}). (b) Long-range transverse Ising model for initial states with $\{\varphi/2\pi = 0.0\}$ and $\{\varphi/2\pi = 0.05\}$. The color bar displays the unscaled difference $\Delta D^2(t)$. The trajectories need not follow straight lines and are obtained from Eq. (\ref{propagator}).}
    \label{fig:Bloch}
\end{figure*}
In vector notation the derivative of the line element is
\begin{equation}
\left(\frac{\dd s}{\dd t}\right)^{2}=\frac{v^{2}-|\vb r\times \vb v|^{2}}{4(1-r^{2})},
\end{equation}
where we introduce the velocity $\vb v=\frac{\dd \vb r}{\dd t}$ of the Bloch vector. Under typical thermalization (\ref{bv}) we find
\begin{equation}
\frac{\dd s}{\dd t}=\frac{\sqrt{d^{2}-|\vb r_{\infty}\times \vb d|^{2}}}{2\sqrt{1-r^{2}(f(t))}}|\dot{f}(t)|,
\end{equation}
where we denote $f(t)=|\chi(t)|^{2}$ for simplicity and $\dot{f}(t)=\dd f(t)/\dd t$. Hereafter we assume that $f(t)$ decays monotonically, i.e. $\dot{f}(t)<0$ for $t>0$. This appears to be satisfied in our numerical simulations and is reasonable if we only consider the relaxation process toward the stationary state without the subsequent statistical oscillations about it. Thus we define the whole trajectory length as $l(t)$ for $t$ that is greater than the relaxation time scale, but smaller than the typical time of oscillation onset. Hence we have
\begin{equation}
l(t)=\frac{d}{2}\int_{f(t)}^{1}\frac{\dd f^{\prime}(t)}{\sqrt{1-\frac{d^{4}}{d^{2}-|\vb {d}\times \vb r_{\infty}|^{2}}\left( f^{\prime}(t)+\frac{\vb d\cdot \vb r_{\infty}}{d^{2}}\right)^{2}}}.
\end{equation}
Introducing a new variable
\begin{equation}
\zeta(f(t))=\frac{d^{2}}{\sqrt{d^{2}-|\vb d\times \vb r_{\infty}|^{2}}}\left( f(t)+\frac{\vb d\cdot \vb r_{\infty}}{d^{2}}\right),
\end{equation}
the trajectory length becomes
\begin{eqnarray}
l(t)&=&\frac{\sqrt{d^{2}-|\vb d\cross \vb r_{\infty}|^{2}}}{2d}\int_{\zeta(f)}^{\zeta(1)}\frac{\dd \zeta}{\sqrt{1-\zeta^{2}}}\notag\\
&&=\frac{\sqrt{d^{2}-|\vb d\times \vb r_{\infty}|^{2}}}{2d}\{\arcsin(\zeta(1))-\arcsin(\zeta(f(t))) \}.
\end{eqnarray}
In the long-time limit $t\rightarrow\infty$ we have $f(t)\rightarrow 0$ such that the remaining path length at time $t$ is
\begin{equation}
R(t)=\frac{\sqrt{d^{2}-|\vb d\times \vb r_{\infty}|^{2}}}{2d}\{\arcsin(\zeta(f(t)))-\arcsin(\zeta(0))\}.
\end{equation}

We end this Appendix with an illustration of the geometrical picture behind the (non-)equivalence between geodesic QME and IQME, see \reffig{fig:qme_and_iqme_equivalence}.

\section{Averaged propagator approach} \label{app:averaged_propagator}

We begin with the exact expression
\begin{equation}
    \langle \hat{O}(t) \rangle = \sum_{\mu} \rho_{0\mu\mu} O_{\mu\mu} + \sum_{\mu \neq \nu} \rho_{0\mu\nu} O_{\nu\mu} e^{i\omega_{\mu\nu}t},
\end{equation}
where we have introduced the transition frequencies $\omega_{\mu\nu}=E_{\nu}-E_{\mu}$. The time dependence $\delta O(t)$ comes from the second term. Writing down all matrix elements in the eigenbasis of $H_0$, we obtain
\begin{equation}
    \delta O(t)=\sum \rho_{0\alpha_0\beta_0}O_{\beta\alpha}c_\mu(\alpha_0)c_\nu(\beta_0)c_\mu(\alpha)c_\nu(\beta)e^{i\omega_{\mu\nu}t},
\end{equation}
where the sum runs over all indices and $\mu\neq\nu$ is implied. Following \cite{Nation2018,Nation2019}, the average of the four-point correlation over all realizations of $V_{\alpha\beta}$ is
\begin{align}
\mathbb{E}[c_{\mu}(\alpha_{0}) c_{\nu}(\beta_{0}) c_{\mu}(\alpha) c_{\nu}(\beta)] = \Lambda(\mu, \alpha_{0}) \Lambda(\nu, \beta_{0}) \delta_{\alpha_{0}\alpha} \delta_{\beta_{0}\beta} \nonumber \\ 
- \frac{\Lambda(\mu, \alpha_{0}) \Lambda(\nu, \alpha_{0}) \Lambda(\mu, \alpha) \Lambda(\nu, \alpha) }{\Lambda^{(2)}(\mu, \nu)} \delta_{\alpha_{0}\beta_{0}} \delta_{\alpha\beta} \nonumber \\
- \frac{\Lambda(\mu, \alpha_{0}) \Lambda(\nu, \alpha_{0}) \Lambda(\mu, \beta_{0}) \Lambda(\nu, \beta_{0})}{\Lambda^{(2)}(\mu, \nu)}\delta_{\alpha_{0}\beta} \delta_{\beta_{0}\alpha}.
\end{align}
We have used the abbreviation $\Lambda^{(2)}(\mu,\nu)=\sum_\alpha\Lambda(\mu,\alpha)\Lambda(\nu,\alpha)$. The second and third terms reflect the non-Gaussian correlations due to orthonormality of the eigenvectors. In Appendix C of \cite{Nation2019} it is proven that the third term gives a negligible $\mathcal{O}(\omega_0/\Gamma_\alpha)$ contribution to the evolution of a sparse observable (and in particular for a local observable). There the calculations have been explicitly carried out for a pure initial state, but the corrections needed to generalize them for a mixed state are minor. The first two terms lead to
\begin{align}
    &\delta O(t)=\sum_{\alpha_0\beta_0}\rho_{0\alpha_0\beta_0}O_{\beta_0\alpha_0}\sum_{\mu\neq\nu}\Lambda(\mu,\alpha_0)\Lambda(\nu,\beta_0)e^{i\omega_{\mu\nu}t} \nonumber \\ &-
    \sum_{\alpha_0\beta_0}\rho_{0\alpha_0\beta_0}\delta_{\alpha_0\beta_0}\sum_{\mu\neq\nu}\Lambda(\mu,\alpha_0)\Lambda(\nu,\beta_0)e^{i\omega_{\mu\nu}t}\sum_\alpha\frac{\Lambda(\mu,\alpha)\Lambda(\nu,\alpha)}{\Lambda^{(2)}(\mu,\nu)}O_{\alpha\alpha}
\end{align}
We introduce the averaged matrix element
\begin{equation}
    \bar O_{\mu\nu}=\sum_\alpha q_\alpha^{\mu\nu}O_{\alpha\alpha},
    \quad q_\alpha^{\mu\nu}\equiv\frac{\Lambda(\mu,\alpha)\Lambda(\nu,\alpha)}{\Lambda^{(2)}(\mu,\nu)}.
\end{equation}
Upon substitution we get
\begin{equation}
    \delta O(t)=\sum_{\alpha_0\beta_0}\rho_{0\alpha_0\beta_0}\sum_{\mu\neq\nu}\Lambda(\mu,\alpha_0)\Lambda(\nu,\beta_0)(O_{\beta_0\alpha_0}-\bar O_{\mu\nu}\delta_{\alpha_0\beta_0})e^{i\omega_{\mu\nu}t}.
\end{equation}
The weights $q_\alpha^{\mu\nu}$ sum to 1 and peak at $\mu,\nu\approx \alpha$. If the diagonal ETH (microcanonical) average $O_\text{ETH}(E_\mu)=\sum_\alpha \Lambda(\mu,\alpha)O_{\alpha\alpha}$ varies slowly on the scale $\Gamma_\alpha$, then we can make the approximation
\begin{equation}
    \bar O_{\mu\nu}\approx \bar O_{\alpha_0}\equiv \sum_\mu \Lambda(\mu,\alpha_0)O_\text{ETH}(E_\mu),
\end{equation}
which directly leads to
\begin{equation}
    \delta O(t)\approx\sum_{\alpha_0\beta_0}\rho_{0\alpha_0\beta_0}(O_{\beta_0\alpha_0}-\bar O_{\alpha_0}\delta_{\alpha_0\beta_0})\sum_{\mu\neq\nu}\Lambda(\mu,\alpha_0)\Lambda(\nu,\beta_0)e^{i\omega_{\mu\nu}t}.
\end{equation}
By the definition of $g_\alpha(t)$, $\sum_\mu\Lambda(\mu,\alpha_0)e^{-iE_\mu t}=g_{\alpha_0}(t)e^{-iE_{\alpha_0} t}$. Changing $\mu\to\nu,\alpha_0\to\beta_0$ and taking the complex conjugate, $\sum_\nu\Lambda(\nu,\beta_0)e^{iE_\nu t}=g_{\beta_0}^*(t)e^{iE_{\beta_0} t}$. Thus
\begin{align}\label{eq:deltaO_intermediate}
    \delta O(t)=
    \sum_{\alpha_0\beta_0}\rho_{0\alpha_0\beta_0}O_{\beta_0\alpha_0}g_{\alpha_0}(t)e^{-iE_{\alpha_0} t}g_{\beta_0}^*(t)e^{iE_{\beta_0} t}\nonumber \\ 
    -\sum_{\alpha_0}\rho_{0\alpha_0\alpha_0} \bar O_{\alpha_0}g_{\alpha_0}(t)e^{-iE_{\alpha_0} t}g_{\alpha_0}^*(t)e^{iE_{\alpha_0} t}.
\end{align}
Now we introduce the averaged propagator $G_{\alpha\beta}=\delta_{\alpha\beta}g_{\alpha}(t)e^{-iE_{\alpha} t}$ and find 
\begin{align}
    \delta O(t)=
    \sum_{\alpha_0\beta_0}G_{\alpha_0\alpha_0}\rho_{0\alpha_0\beta_0}G^\dagger_{\beta_0\beta_0}O_{\beta_0\alpha_0}-\sum_{\alpha_0}G_{\alpha_0\alpha_0}\rho_{0\alpha_0\alpha_0}G_{\alpha_0\alpha_0}^\dagger \bar O_{\alpha_0}.
\end{align}
In the second sum we can make the approximation that $\bar O_{\alpha_0}\approx \qmean{\hat O}_\infty$ is almost constant for $\alpha_0$ in the support of $\rho_{0\alpha_0\alpha_0}$. Then
\begin{equation}
    \delta O(t)\approx \Tr(\hat G\hat \rho_0\hat G^\dagger \hat O)-\qmean{\hat O}_\infty\Tr(\hat G\hat\rho_0\hat G^\dagger ),
\end{equation}
which is equivalent to the expression in the main text. Alternatively, if $\Gamma_\alpha$ depends weakly on $\alpha$, we can make the approximation that $G_{\alpha_0\alpha_0}G_{\alpha_0\alpha_0}^\dagger=|g_{\alpha_0}(t)|^2\approx \sum_{\alpha_0}\rho_{0\alpha_0\alpha_0}G_{\alpha_0\alpha_0}G_{\alpha_0\alpha_0}^\dagger=\Tr(\hat G\hat \rho_0\hat G^\dagger)$, which leads to the same result with $\qmean{\hat O}_\infty=\sum_{\alpha_0}\rho_{0\alpha_0\alpha_0}\bar O_{\alpha_0}$. Finally, the time evolution of an observable becomes
\begin{equation}
\langle \hat{O}(t)\rangle={\rm Tr}(\hat{G}\hat{\rho}_{0}\hat{G}^{\dag}\hat{O})+\langle \hat{O}\rangle_{\infty}(1-{\rm Tr}(\hat{G}\hat{\rho}_{0}\hat{G}^{\dag})).\label{propagato_a}
\end{equation}
Fig. \ref{fig:Bloch} compares the Bloch-vector trajectories obtained under the two approaches. As discussed above, the typicality framework preserves the trajectory direction, which is seen in Fig. \ref{fig:Bloch}(a) for the multimode quantum Rabi model across different initial states. By contrast, the averaged-propagator approach in Fig. \ref{fig:Bloch}(b) for the long-range transverse Ising model exhibits a departure from straight-line evolution. In both panels, the color bar encodes the difference in squared trace-distances $\Delta D^2(t)$ (cube-rooted in panel (a) to sharpen contrast near zero), while the $\times$ markers indicate the Mpemba crossing time $\tau$.

As a consistency check, we now consider the case of $\Gamma_\alpha=\const$, i.e. $g_\alpha(t)=g(t)$ does not change with $\alpha$. \refeq{eq:deltaO_intermediate} simplifies to
\begin{align}
    \delta O(t)&=
    |g(t)|^2\sum_{\alpha_0\beta_0}\rho_{0\alpha_0\beta_0}e^{iE_{\beta_0} t}O_{\beta_0\alpha_0}e^{-iE_{\alpha_0} t}-|g(t)|^2\sum_{\alpha_0}\rho_{0\alpha_0\alpha_0} \bar O_{\alpha_0}=\nonumber \\ 
    &= |g(t)|^2\qty(\Tr(\hat\rho_0e^{i\hat H_0t}\hat O e^{-i\hat H_0t})-\qmean{\hat O}_\infty).
\end{align}
The quantity $\qmean{\hat O(t)}_{\hat H_0}\equiv\Tr(\hat\rho_0e^{i\hat H_0t}\hat O e^{-i\hat H_0t})$ represents the evolution of the observable under the unperturbed Hamiltonian. Collecting all terms, the simplified expression is
\begin{equation}
    \qmean{\hat O(t)}=\qty(\qmean{\hat O(t)}_{\hat H_0}-\qmean{\hat O}_\infty)|g(t)|^2+\qmean{\hat O}_\infty,
\end{equation}
which coincides with an earlier result derived in \cite{Nation2019}.
\begin{figure}[t]
    \centering
    \includegraphics{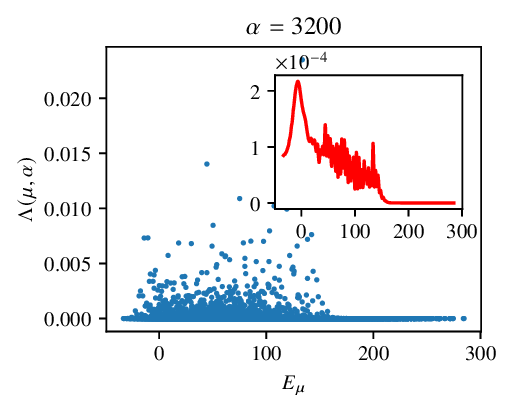}
    \caption{$\Lambda(\mu,\alpha)$ in the multimode quantum Rabi model for $\alpha=\mathcal{N}/5=3200$. The main figure displays the raw numerical data and the inset shows its smoothing using a Gaussian filter with a standard deviation $\sigma=100$. Model parameters are identical to the ones in the main text.}
    \label{fig:spin_boson_deutsch_not_working_Lambda}
\end{figure}

\section{Failure of the state-resolved relaxation approach for the multimode quantum Rabi model}\label{app:deutsch_fails_for_spin_boson}

The choice of $\hat H_0$ and $\hat V$ is not unique, but it is natural to pick
\begin{equation}
    \hat H_0=\sum_{i=1}^{n}\omega_{i}\hat{a}_i^\dagger \hat{a}_i+\Omega_x\sigma_{x}+\sigma_{x}\sum_{i=1}^{n}g_i(\hat{a}_i^\dagger+\hat{a}_i),\quad \hat V=\Omega_y\sigma_{y}+\Omega_z\sigma_{z}.
\end{equation}
This way $\hat H_0$ can be diagonalized analytically and $\hat V$ is a perturbation. Using exact diagonalization we find the overlaps $c_\mu(\alpha)$ and the function $\Lambda(\mu,\alpha)= c_\mu^2(\alpha)$. The example shown on \reffig{fig:spin_boson_deutsch_not_working_Lambda} illustrates that the characteristic width $\Gamma_\alpha$ is comparable with the total energy range of the truncated Hilbert space. This is problematic, as the state-resolved relaxation approach assumes that the density of states is approximately constant over a width $\Gamma_\alpha$, which is not true in our case.

\end{appendix}

\end{document}